# Global Geometry Optimization of Thermoelectric MetaLegs working at Maximum Performance

Xanthippi Zianni*

Department of Aerospace Science and Technology, School of Science, National and Kapodistrian University of Athens, Greece.

*Corresponding author, Email: xzianni@uoa.gr

## Abstract

The geometrical design of thermoelectric (TE) legs provides an additional route to controlling performance beyond intrinsic material optimization. A recent study of bare TE metamaterials established an optimal geometry criterion under convective conditions, based on the balance between internal heat conduction and external convection. Here, the geometry-dependent performance and optimization of complete TE MetaLegs, comprising a geometry-modulated metamaterial and two metallic contacts, are investigated. Building on the conductance-retention factor $g$, defined as the conductance ratio between a geometry-modulated structure and its uniform reference, the analytical scaling formalism is extended to complete MetaLegs, accounting for Peltier heat generated by the Seebeck-coefficient mismatch at metal–metamaterial interfaces. Analytical predictions are validated by finite-element simulations. The results show that TE performance is governed by $g$: MetaLegs with different modulation profiles but identical $g$ exhibit the same performance under identical material properties and operating conditions. Under fixed-temperature conditions, output power decreases with decreasing $g$. Under convective conditions, geometry modulation enhances the temperature difference and conversion efficiency, while output power exhibits a maximum at an optimal $g$. Interfacial Peltier heat leaves the open-circuit voltage unchanged but modifies the current–voltage characteristics and increases apparent electrical resistance. A global optimization condition for maximum output power is derived, showing that the optimal $g$ depends on the Biot number and intrinsic material TE properties. The criterion identifies the optimal $g$ independently of the specific geometry, enabling its translation into characteristic geometric dimensions. These findings establish a framework for the systematic design of TE MetaLegs for maximum power generation.

# 1. Introduction

Thermoelectric (TE) energy conversion provides a solid-state approach to converting heat directly into electrical energy, offering opportunities for waste-heat recovery and autonomous power generation without moving parts [1–3]. Its potential applications range from distributed energy harvesting and industrial thermal management to autonomous sensors and compact power sources for emerging electronic technologies [4–6]. The performance of a TE device, however, is determined not only by the intrinsic transport properties of its constituent materials but also by the geometry of the TE elements, their electrical and thermal contacts, and the thermal boundary conditions under which they operate.

At the material level, TE performance is commonly characterized by the dimensionless figure of merit, $ZT = \sigma S^2 T/k$, where $S$, $\sigma$ and $k$ denote the Seebeck coefficient, electrical conductivity, and thermal conductivity, respectively. Considerable research has focused on improving these properties through material composition, microstructural engineering, carrier-concentration control, and the manipulation of electronic and phononic transport [7–11]. At the device level, however, the achievable efficiency and electrical power also depend strongly on the thermal resistance of the TE element, its electrical resistance, the thermal coupling to the heat reservoirs, and losses associated with interfaces and contacts. Consequently, improvements in intrinsic material properties do not necessarily translate directly into corresponding improvements in device performance.

Geometry provides an additional design parameter for controlling TE transport. In conventional prismatic legs, the length and cross-sectional area determine the electrical and thermal resistances and therefore influence the trade-off between maintaining a temperature difference and delivering electrical power [12,13]. Beyond this conventional optimization of leg dimensions, geometry modulation was proposed as an alternative strategy to modify TE material’s transport properties and enhance the figure of merit [14-20]. It was theoretically demonstrated that geometry modulation offers a means of modifying the transport properties through deliberate variations of the cross-section and the spatial arrangement of the material. Research on macroscale TE legs based on geometry-modulated materials has expanded considerably, with increasing attention to the investigation of different geometrical configurations and their potential for performance enhancement including numerical modelling, comparisons of alternative geometries and computational optimization, including topology optimization [21–27]. While geometry-modulation was proposed in early thermoelectric studies, its practical relevance has increased significantly with the availability of advanced fabrication methods capable of producing complex three-dimensional architectures [28-32]. The rapid development of additive manufacturing, direct ink writing, and advanced microfabrication techniques has accelerated research in this area by enabling the fabrication of geometrically complex TE components and facilitating the first experimental assessments of geometry-driven performance enhancement. Consequently, a growing body of work is now devoted to the exploration of non-cuboid TE architectures and their integration into practical devices. This research activity highlights the growing importance of geometrical design as a means of controlling TE transport and improving device performance.

Alongside the investigation of individual geometrical configurations, an important objective is to establish a general physical framework that describes the influence of geometry on TE performance and provides optimization criteria applicable to different geometries. Such a framework can move the design process beyond the case-by-case search for favorable configurations, providing a common physical basis for understanding and optimizing geometry-modulated TE structures. A framework of this kind was recently developed for TE metamaterials [21,33], establishing the basis for extending the geometry-optimization approach to complete thermoelectric devices. The present work takes this next step by extending the previously developed formalism for bare metamaterials to complete TE MetaLegs, which comprise the TE material and its metallic contacts (Figure 1). The contacts introduce an additional physical contribution arising from the Seebeck-coefficient mismatch at the metal–TE material interfaces, which generates Peltier heat during operation. This interfacial effect is incorporated into the analysis to determine its influence on the performance and optimal geometry of the complete TE MetaLeg.

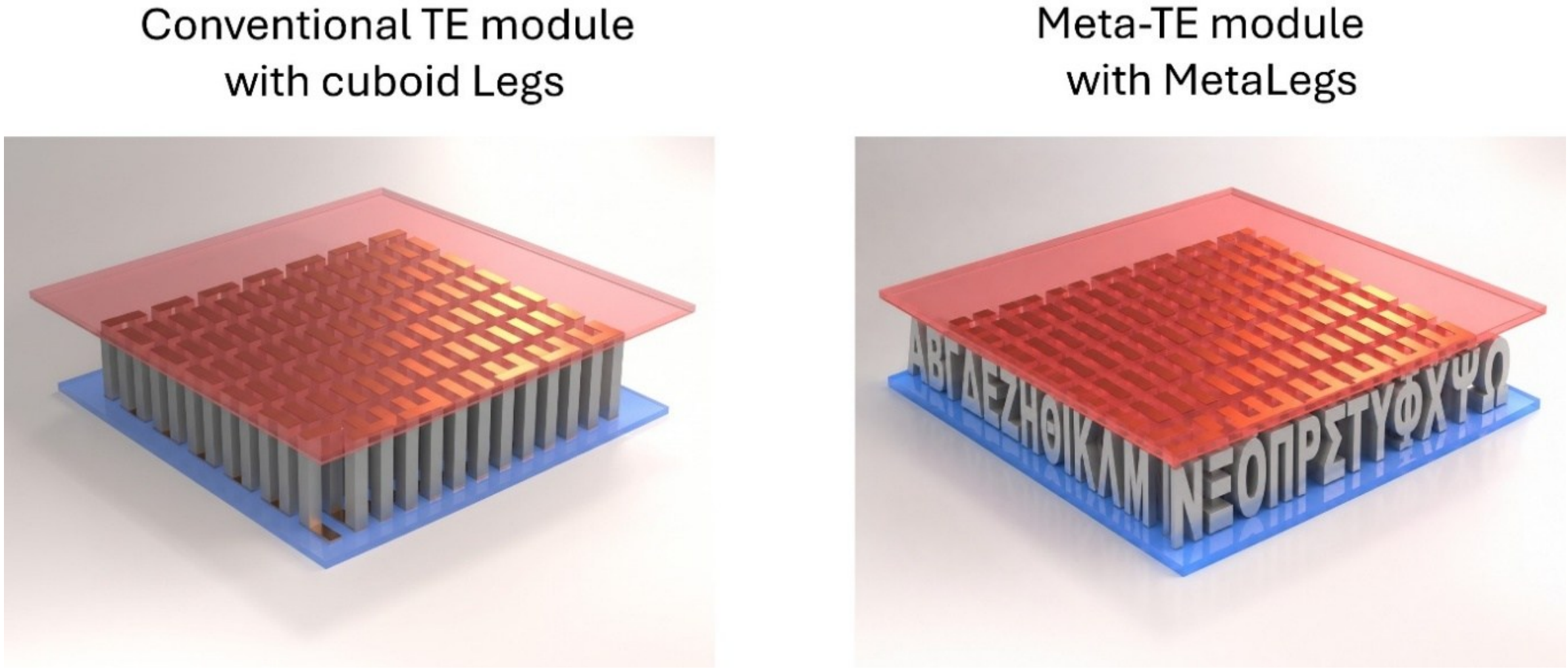

**Figure 1.** Three-dimensional representations of a conventional TE module with cuboid legs (left) and a TE module incorporating geometry-modulated MetaLegs (right). The upper and lower substrate plates, TE legs, and metallic electrical contacts are illustrated in both configurations. The Greek letters in the MetaLeg module symbolically represent different geometry-modulation profiles that can exhibit equivalent TE performance when designed to have the same optimal conductance-retention factor through the global geometry optimization approach.

Geometry modulation can affect transport through mechanisms that should be distinguished according to the relevant length scale. At the nanoscale, changes in the electronic and phononic spectra, confinement, and boundary scattering may modify the intrinsic transport coefficients [15,18]. At larger length scales, where the material properties can be treated as geometry-independent, modulation can nevertheless alter the effective electrical and thermal conductances through geometrical restrictions on transport. Transport is limited through reduced *transmissivity*—a purely geometrical effect that is fundamentally different from traditional boundary or interface scattering mechanisms [18-21]. Reduced *transmissivity* decreases thermal conductance and enhances temperature gradients and TE efficiency. It also decreases electrical conductance and the output power under fixed temperature operating conditions. Under convective operating conditions, it may result in enhanced output power and improved TE performance [21,33].

A useful description of this structural effect is provided by the *conductance retention factor* (CRF), $g$, defined as the ratio of the conductance of a geometry-modulated structure to that of a corresponding reference structure with uniform geometry. In the framework considered here, the electrical and thermal conductances are reduced by the same geometrical factor. The resulting formalism establishes a direct scaling connection between the CRF and the TE performance metrics, allowing different geometrical configurations to be compared through a common parameter [21]. In particular, it has been shown that the effect of geometry modulation depends critically on the thermal boundary conditions. Under fixed-temperature boundary conditions, reducing the CRF increases the electrical resistance without providing a corresponding increase in the imposed temperature difference. Under convective boundary conditions, in contrast, reduced thermal conductance can increase the temperature difference sustained across the thermoelectric material. This may improve efficiency and, for an appropriate degree of modulation, can also enhance the electrical output power. The resulting competition between internal heat conduction and external convection gives rise to a geometry-optimization condition that can be expressed in terms of the CRF and the operating conditions [21,33].

Despite this progress, optimization of the TE material alone does not fully describe the operation of a practical TE leg. A device-level TE element consists of the active material together with the metallic contacts that connect it to the external electrical circuit and the thermal reservoirs. Contact resistance and thermal contact resistance can introduce additional losses and reduce the performance benefits obtained through geometrical design [33]. Even when these parasitic resistances are negligible, however, an additional interfacial TE effect remains. A difference between the Seebeck coefficients of the TE material and the metallic contacts produces a discontinuity in the Peltier coefficient at their interfaces. Under electrical current, this discontinuity gives rise to interfacial Peltier heating or cooling. Unlike an ordinary, current-independent contact resistance, this heat exchange is coupled to the electrical current and to the thermal boundary conditions. It can therefore modify the temperature distribution and the effective thermoelectric response of the complete device.

The distinction between the TE material alone and the contacted device is particularly relevant under convective operating conditions. When the temperatures at the external boundaries are prescribed, interfacial Peltier heat can be exchanged with the thermal reservoirs without necessarily changing the temperature difference imposed across the active material. Under convective conditions, however, the boundary temperatures are not fixed independently of the heat flux. The interfacial Peltier contribution can then modify the balance between heat conduction within the TE element and heat exchange with the surroundings. This coupling affects the current–voltage characteristics, the apparent electrical resistance, and the dependence of output power on geometry. Accordingly, a geometry-optimization criterion derived for the TE metamaterial alone cannot automatically be assumed to remain valid for the complete contacted element.

In this work, the geometry-optimization framework for TE metamaterials is extended to TE MetaLegs, defined here as geometry-modulated TE materials connected to metallic contacts at their two ends (Figure 1). The analysis focuses on the influence of the interfacial Peltier heat associated with the Seebeck-coefficient mismatch between the active material and the contacts. Analytical expressions are developed to describe the dependence of the temperature difference, open-circuit voltage, electrical response, and output power on the conductance retention factor and the operating conditions. The analytical results are compared with finite-element calculations, and the resulting formalism is used to derive a global geometry optimization condition for maximum output power under convective boundary conditions.

The central objective is to establish how the interfacial TE effect modifies the geometry-dependent performance of a TE element and how this modification should be incorporated into its optimal design. In particular, the analysis identifies the role of the thermal boundary conditions and the intrinsic material figure of merit in determining the optimal CRF. The resulting criterion provides a route from a general performance condition to the geometrical parameters of a selected material structure, without requiring the optimization to be repeated independently for every possible geometry (Figure 1).

The paper is organized as follows. Section 2 presents the transport model, numerical methodology, and assumptions used in the analytical treatment. Section 3 first summarizes the geometry-dependent performance of the TE metamaterial without contacts, then examines the effect of metallic contacts and interfacial Peltier heat on the performance of the complete MetaLeg. Finally, a global geometry optimization condition is derived and applied to the design of optimized structures. The main findings and their implications for thermoelectric device design are summarized in Section 4.

## 2. Model and methodology

The TE structures are investigated using the finite-element method (FEM), in which they are discretized into individual computational cells. An electrical potential difference, $\Delta V$, and a thermal driving force $\Delta T$ are applied across two opposite sides of the structure. The electrical current density, $\boldsymbol{J}$, and heat-flux density, $\boldsymbol{q}$, are calculated using the TE transport relations [1-3]:

$$\boldsymbol{J} = -\sigma(\nabla V + S\nabla T) \tag{1a}$$

$$\boldsymbol{q} = -k\,\nabla T + ST\boldsymbol{J} \tag{1b}$$

The spatial distributions of the electrical potential, $V$, and absolute temperature, $T$, are determined by applying the conditions of electrical-current continuity and energy conservation [34]:

$$\nabla \cdot \boldsymbol{J} = 0 \tag{2a}$$

$$\nabla \cdot \boldsymbol{q} = -\nabla V \cdot \boldsymbol{J} \tag{2b}$$

The numerical model is applied to both geometry-modulated TE materials without metallic contacts (bare metamaterials) and TE MetaLegs incorporating metallic contacts. In the latter case, the contacts are explicitly included as finite regions of the computational domain, with their own electrical conductivity, thermal conductivity, and Seebeck coefficient. The TE material and metallic regions are therefore treated as distinct transport domains within the same composite structure. The difference between the Seebeck coefficients of the metal and the TE material gives rise to a discontinuity in the Peltier coefficient at the metal–TE material interfaces. Consequently, when an electrical current flows through the MetaLeg, interfacial Peltier heating or cooling contributes to the coupled thermal and electrical response of the complete structure.

The calculations consider both fixed-temperature and convective thermal boundary conditions. Under fixed-temperature conditions, the temperatures at the external boundaries are prescribed. Under convective conditions, heat exchange with the hot and cold thermal reservoirs is described through the corresponding heat-transfer coefficients. The temperature distribution and the temperature difference sustained across the thermoelectric material are then determined by balance between internal heat conduction and heat exchange with the external environment upon continuity of electrical and energy currents. In the MetaLeg configuration, this balance also incorporates the influence of the interfacial Peltier contribution.

The simulation method has previously been validated through comparison with experimental data and standard finite-element calculations [33], as well as with the derived analytical formalism. Calculations performed for different materials, dimensions, and temperature gradients supported the findings and conclusions of the present work.

Analytical formalism is derived within a one-dimensional transport model using average thermoelectric transport properties. The treatment adopts the commonly used approximations of negligible Joule and Thomson effects. The analytical model describes the geometry dependence of the TE performance in terms of the CRF, $g$, and is extended to account for the influence of the metallic contacts and the associated interfacial Peltier heat. Good agreement is found between the numerical simulations and the analytical formalism.

Representative comparisons between the simulations and analytical results are presented for two TE materials with different transport properties and operating temperatures. The first is n-type $Bi_2Te_{2.7}Se_{0.3}$, characterized by electrical conductivity $\sigma = 6.2X10^5$ $Sm^{-1}$, Seebeck coefficient $S = 1.2X10^{-4}$ V/K, and thermal conductivity $k = 1.82$ $Wm^{-1}$ $K^{-1}$, hot-reservoir temperature $T_h = 400$ K, and cold ambient temperature $T_a = 300$ K [35]. The second material is $Cu_2Se$, with for $\sigma = 0.24X10^5$ $Sm^{-1}$, $S = 1.4X10^{-4}$ V/K, $k = 0.4$ $Wm^{-1}$ $K^{-1}$, $T_h = 873$ K, and $T_a = 300$ K [28]. In the simulations, for the metallic contacts are used: $\sigma = 1.72X10^8$ $Sm^{-1}$, $S = 1.5X10^{-6}$ V/K, and $k = 400$ $Wm^{-1}$ $K^{-1}$. In the figures are shown results for legs with length $L=8$ mm and cross-sectional area $A=4X4$ $mm^2$.

## 3. Results and Discussion

The performance of the TE energy conversion is typically evaluated using the material’s figure of merit $ZT$, the TE efficiency $\eta$ and the maximum output power $P_{max}$:

$$ZT = \frac{\sigma S^2 T}{k} \tag{3}$$

$$\eta = \frac{P_{el}}{Q_{in}} \tag{4}$$

$$\eta_{max} = \frac{\Delta T}{T_h} \frac{\sqrt{1 + ZT} - 1}{\sqrt{1 + ZT} + \frac{T_c}{T_h}} \tag{4a}$$

$$P_{max} = \frac{V_{OC}^2}{4\, R_{el}} = \frac{S^2 \Delta T^2}{4\, R_{el}} \tag{5}$$

where $P_{el}$ is the electrical output power, $Q_{in}$ the incoming thermal power. $n$ is the TE efficiency. $T_h$ and $T_c$ denote the temperature at the hot and cold outer surfaces of the TE leg respectively and $\Delta T$ is the temperature difference across them. $P_{max}$ is the maximum electrical output power, $V_{OC}$ is the open circuit voltage, and $R_{el}$ is its electrical resistance of the TE leg.

To improve the TE efficiency, it is essential to enhance the intrinsic material’s figure of merit $ZT$ and maintain a large temperature difference $\Delta T$ across the TE leg [Equation (4b)]. The value of $ZT$ can be increased by engineering the material microscale morphology to optimize the transport properties: $\sigma$, $S$, and $k$. Preserving a high $\Delta T$ requires reducing the parasitic heat flow by minimizing the thermal conductance of the leg $G_{th}$. For large output power, it is additionally required low electrical resistance $R_{el}$ [Equation (5)] Resistances (both electric and thermal) include contributions from the intrinsic (bare) TE material and device level contributions such as from metal contacts. We proceed discussing first the effect of geometry modulation on the performance of the bare TE metamaterial and then on the TE MetaLeg including metal contacts attached to the metamaterial.

## 3.1. Thermoelectric performance of bare metamaterials

At the macroscopic scale, typical TE legs have dimensions in the millimetric range, for which geometrical modification does not intrinsically alter the material transport properties. In particular, the electrical conductivity, Seebeck coefficient, and thermal conductivity, and consequently the intrinsic figure of merit $ZT$, remain unchanged. Nevertheless, the electrical and thermal resistances depend on the geometry and dimensions of the TE element. This provides an additional degree of freedom for controlling its effective transport conductances and, consequently, its TE performance.

A fundamental characteristic of the geometry modulation considered here is that it affects electrical and thermal transport in the same manner. Both the electrical and thermal conductances decrease by the same geometrical factor:

$$\frac{G_{el}^{b}}{G_{el.o}^{b}} = \frac{G_{th}^{b}}{G_{th,o}^{b}} \tag{6}$$

This relation shows that, at the macroscopic scale, electrical and thermal conduction remain coupled in geometry-modulated materials, as in their uniform-geometry counterparts. This leads to a characteristic scaling behavior of the TE performance metrics with the ratio of the conductances $g$ [21,33]:

$$g(\chi) \equiv \frac{G^{b}}{G_{o}^{b}} \tag{7}$$

Here, the electrical and thermal conductances refer to those of the geometry-modulated material and the corresponding reference material, respectively. Their ratio, $g$, is defined as the *conductance retention factor* (CRF). It quantifies the reduction in conductance resulting from geometry modulation, with $g=1$ corresponding to the reference uniform geometry and $g<1$ to a geometry-modulated structure with reduced conductance. In general, $g$ depends on the geometrical parameters $\{\chi\}$ characterizing the structure.

For example, in geometries with cross-sectional constrictions, the CRF can be expressed in terms of the geometrical *Transmissivity*, $Tr$, defined as the ratio of the constricted cross-sectional area, $A_c$, to the reference cross-sectional area, $A$ [20]:

$$g(Tr) \sim Tr^{n} \tag{8}$$

$$Tr \equiv \frac{A_c}{A} < 1 \tag{9}$$

The exponent $n$ depends on the details of the *constricted* geometry, including the number and density of constrictions. It is approximately 0.5 for a single constriction and approaches unity for multiple constrictions and extended geometrical modulation. Equation (8) therefore provides a direct connection between the geometrical dimensions and the effective conductance of the structure. More generally, the functional dependence $g(\{\chi\})$ characterizes the particular geometry and provides the basis for translating a desired CRF into specific geometrical dimensions.

The effect of geometry modulation on TE operation depends critically on the thermal boundary conditions. Under convective operation, reducing the thermal conductance of the TE material increases the temperature difference sustained across it. This dependence is described by:

$$\Delta T = \frac{hA}{G_{th}^{b} + hA} \Delta T_{max} \tag{10}$$

Here, $h$ denotes the effective convection coefficient, $h \equiv h_1 h_2/(h_1 + h_2)$ ,which combines the heat-transfer coefficients $h_1$ and $h_2$ at the hot and cold boundaries, respectively. The effective coefficient accounts for the thermal coupling between the material and the external reservoirs. For fixed temperatures at the hot and cold surfaces ( $h_1 = h_2 = \infty)$), the temperature difference across the material is prescribed ($\Delta T = \Delta T_{max} = T_h - T_\alpha$). Under convective conditions, however, the temperature difference is determined by the competition between the internal thermal conductance of the material and the external convective heat transfer.

Combining the conductance relation of Equation (7) with the thermal relation of Equation (10) gives [21,33]:

$$\Delta T = \frac{hL/k}{g + hL/k} \Delta T_{max} \tag{11}$$

where $L$ is the length of the TE material along the direction of the applied temperature gradient. Equation (11) shows that the temperature difference sustained across a geometry-modulated metamaterial depends on the CRF. In particular, under convective boundary conditions, a reduction in $g$ increases the temperature difference relative to that of the corresponding uniform-geometry material. The resulting relation is:

$$\Delta T \, (g < 1) > \Delta T \, (g = 1) \tag{12}$$

The increase in temperature difference directly affects the TE efficiency. For a given material with unchanged intrinsic transport properties, the efficiency is enhanced when a larger temperature difference is sustained across the active material. Thus, the geometry dependence of the efficiency follows from the temperature-difference scaling:

$$\eta_{max}(g < 1) > \eta_{max} \, (g = 1) \tag{13}$$

Consequently, geometry-modulated structures with $g<1$ can achieve higher TE efficiency than their uniform-geometry counterparts under convective operating conditions. This enhancement arises from the reduction in internal thermal conductance, which allows a larger fraction of the temperature difference between the external reservoirs to be sustained across the TE material.

Equation (11) shows that the temperature difference $\Delta T$ scales with $g$. An important consequence of the scaling formalism is that $\Delta T$, and therefore the efficiency, is determined by the CRF rather than by the specific shape of the geometry modulation. **Different structures with the same $g$ exhibit the same temperature-difference scaling, provided that they have the same material properties and operating conditions.** The geometrical details enter through the functional dependence $g(\{\chi\})$, which relates the CRF to the actual geometrical parameters.

The open-circuit voltage is directly proportional to the temperature difference across the thermoelectric material: $V_{OC} = S \, \Delta T$. Accordingly, geometry modulation under convective boundary conditions also enhances the open-circuit voltage. The dependence of the open-circuit voltage on the CRF is described by:

$$V_{OC} \, (g < 1) > V_{OC} \, (g = 1) \tag{14}$$

The maximum electrical output power is determined by the competition between the open-circuit voltage and the electrical resistance of the thermoelectric element [Equation (5)]. Within the linear current–voltage approximation used for the bare metamaterial, the maximum output power is expressed in terms of these two quantities. Combining this relation with the CRF-dependent expressions for the temperature difference and electrical resistance gives:

$$P^b = \begin{cases} P_o \, g & \text{for fixed temperatures} \qquad (15) \\ P_o \left[ \dfrac{hL/k}{g + hL/k} \right]^2 g & \text{for convective operating conditions} \qquad (16) \end{cases}$$

where $P^b$ denotes the maximum output power of the geometry-modulated metamaterial, and $P_o$ denotes the corresponding output power of the reference cuboid material under fixed temperature difference $\Delta T = \Delta T_{max}$:

$$P_o = \frac{S^2 \Delta T_{max}^2}{4 \, R_{el,o}^b} \tag{17}$$

The electrical resistance of the reference cuboid is denoted by $R_{el,o}^b$ .

Equations (15) and (16) demonstrate that the influence of geometry modulation on output power is also determined by the CRF. Therefore, for a given material and set of operating conditions, different geometries having the same conductance retention factor exhibit the same predicted output-power scaling. This establishes **a global dependence of the thermoelectric performance on *g*, independently of the particular geometry modulation shape.**

The analytical scaling relations for the temperature difference, open-circuit voltage, efficiency, and output power have been compared with finite-element calculations [21]. Their agreement confirms that the CRF provides an effective geometrical descriptor of the TE performance within the assumptions of the model.

The global scaling behavior also provides a practical approach to geometrical design. When the TE performance metrics of a material are plotted against $g$, the resulting curves are independent of the particular geometry modulation shape for a given material and operating condition. This generic dependence is illustrated in the central panel of Figure 2. The specific geometrical configuration enters through the relation $g(\{\chi\})$. Thus, when the performance metrics are expressed in terms of a geometrical parameter such as the transmissivity $Tr$, their dependence reflects the particular structure. The left and right panels of Figure 2 illustrate this approach for single-constriction and multiple-constriction geometries, respectively. These geometry-dependent plots can be used as *design maps*: once the functional relation $g(\{\chi\})$ is known for a particular geometry, the corresponding thermoelectric performance can be determined directly from the universal dependence on $g$. In the case of constricted geometries, for example, the relation between $g$ and $Tr$ allows the performance metrics to be evaluated for different choices of the constricted and reference cross-sectional areas.

The analytical formalism therefore establishes not only whether geometry modulation enhances TE performance, but also how the enhancement depends on the operating conditions and the degree of conductance retention. The conclusions differ substantially between fixed-temperature and convective boundary conditions.

Under fixed-temperature conditions, the temperature difference across the material is imposed and is independent of geometry modulation. Consequently, the TE efficiency remains unchanged, whereas the electrical resistance increases as the CRF decreases. The maximum output power therefore decreases with decreasing $g$, as described by Equation (15). In this operating regime, geometry modulation does not provide a performance advantage in terms of either efficiency or maximum output power. The uniform cuboid geometry, corresponding to $g = 1$, provides the maximum output power.

Under convective boundary conditions, the situation is different. The temperature difference and TE efficiency increase monotonically as $g$ decreases. The open-circuit voltage is enhanced accordingly. However, the simultaneous increase in electrical resistance introduces a competing effect on the maximum output power. As a result, the output power exhibits a non-monotonic dependence on the CRF, as shown in Figure 2 and described analytically by Equation (16).

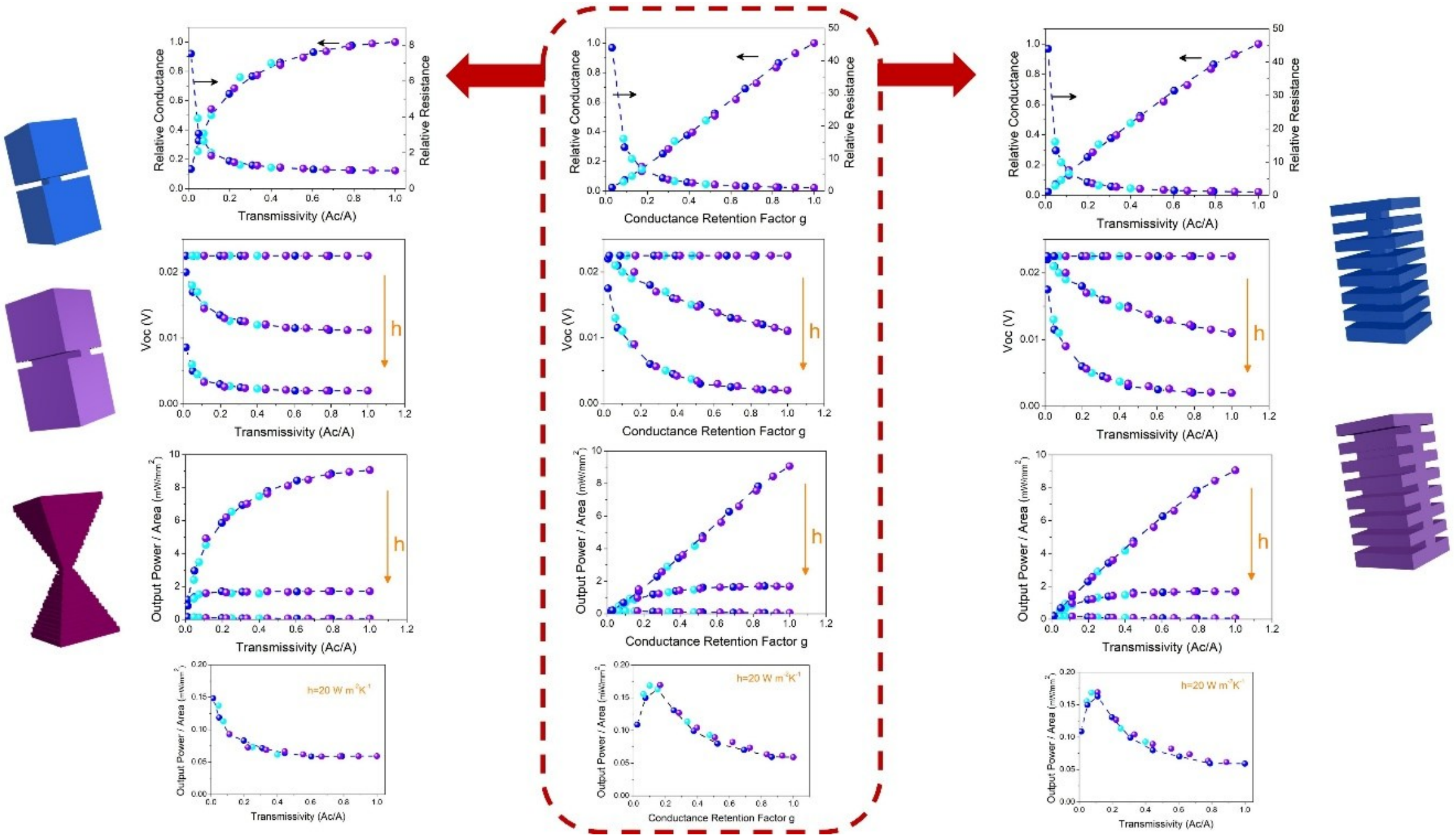

**Figure 2.** Global scaling behaviour of the bare TE metamaterial. The central panels show the dependence of the relative electrical and thermal conductance (or resistance), open-circuit voltage $V_{OC}$, and output power on the conductance-retention factor $g$. The left and right panels show the corresponding dependences on the geometrical transmissivity, $Tr$, for different constricted geometries. The different geometries are represented by distinct constriction profiles, including single- and multiple-constriction configurations. The comparison illustrates how different geometries can be described through a common dependence on g, while their specific geometrical characteristics enter through the relation between $g$ and $Tr$. Data adapted from Ref. [21].

The optimal conductance retention factor, $g_{opt}$, is obtained by maximizing the output-power expression with respect to $g$:

$$g_{opt}^{b} = Bi \equiv hL/k \tag{18}$$

This optimization condition is of fundamental importance because it establishes **that maximum output power is achieved when the internal thermal conduction of the thermoelectric material is balanced with the external convective heat transfer**. The balance is characterized by the Biot number, which relates the external convective heat transfer to the internal thermal conduction. Thus, **the optimum is determined by the operating** **conditions through the Biot number, rather than by the particular shape of the geometry modulation.**

Substitution of the optimal CRF into Equation (16) gives:

$$P_{opt}^{b} = P_o \frac{Bi}{4} \tag{19}$$

This relation establishes the comparison between the maximum output power of the optimized metamaterial under convective conditions and the corresponding reference output power under fixed-temperature conditions.

A further comparison can be made between the optimized metamaterial and the reference cuboid operating under the same convective conditions. Equation (16) can be expressed in the form:

$$P_{opt}^{b} = P_{cub}^{b} \frac{(1 + Bi)^2}{4\,Bi} \tag{20}$$

where the reference output power $P_{cub}^{b}$ corresponds to the cuboid geometry $g=1$ under the same convective boundary conditions. The resulting expression quantifies the enhancement in output power obtained through geometry optimization.

The investigation of the bare thermoelectric metamaterial therefore establishes the following general characteristics:

- The TE performance metrics exhibit a global scaling dependence on the conductance retention factor $g$.
- Under fixed-temperature boundary conditions, geometry modulation leaves the efficiency unchanged but reduces the maximum output power. The uniform geometry is therefore optimal for maximum TE performance.
- Under convective boundary conditions, geometry modulation with $g<1$ enhances the temperature difference and TE efficiency.
- Under convective conditions, the maximum output power exhibits a non-monotonic dependence on $g$, owing to the competition between the enhanced temperature difference and the increased electrical resistance.
- Maximum output power is achieved at an optimal CRF, $g_{opt}$, determined by a balance between internal thermal conduction and external convection.
- The optimization condition is global within the scaling framework: it applies to different geometry modulation shapes through their respective functions $g(\{\chi\})$ .
- Once $g_{opt}$ is determined, the corresponding optimal geometrical parameters can be obtained from the geometry-specific relation between the CRF and the structural dimensions.

These results provide the reference framework for the investigation of TE MetaLegs in the following section. In particular, they establish the performance of the bare metamaterial against which the additional effects of metallic contacts and interfacial Peltier heat can be identified.

### 3.2. Thermoelectric performance of MetaLegs

We now examine how the presence of metallic contact leads modifies the thermoelectric response of geometry-modulated metamaterials. A MetaLeg consists of the thermoelectric metamaterial connected to metallic contacts at its two ends. The contacts are represented explicitly as finite metal regions in the finite-element simulations.

To isolate the effects associated with the Seebeck-coefficient discontinuity at the metal–TE material interfaces, the analytical treatment assumes ideal electrical and thermal interfaces, with negligible interfacial contact resistance. Under this assumption, the electrical and thermal resistances of the metallic regions are small compared with those of the TE leg and can be neglected in the analytical expressions. The finite metal regions are nevertheless retained in the numerical model.

When a current flows through a junction between materials with different Seebeck coefficients, heat is absorbed or released at the interface through the Peltier effect. The magnitude of this interfacial heat contribution is governed by the difference between the Peltier coefficients of the two materials, which is proportional to the difference between their Seebeck coefficients at the local temperature. In a MetaLeg, this interfacial Peltier heat is exchanged with the metallic contacts and the surrounding thermal environment. It therefore modifies the heat balance when the external thermal boundary conditions permit the temperatures at the ends of the TE material to adjust.

The consequences of this effect are evident in the simulated current–voltage characteristics shown in Figures 3(a) and 3(b). The open-circuit voltage, $V_{OC}$, is unchanged by the presence of the metallic contacts. This is expected because, at open circuit, no electrical current flows and hence no current-driven Peltier heat is generated. Under fixed-temperature boundary conditions, the current–voltage characteristics of the bare metamaterial and the corresponding MetaLeg are also identical within the assumptions of the model. In this case, the thermal reservoirs maintain the prescribed temperatures at the boundaries, and the interfacial Peltier heat is exchanged with those reservoirs without changing the temperature difference imposed across the TE material. The electrical resistance is consequently determined by the resistance of the TE leg.

Thus, under fixed-temperature boundary conditions, the formalism of Section 3.1 developed for the bare metamaterial [21,33] remains applicable to the MetaLeg. In particular, the output power decreases monotonically as $g$ decreases. The maximum TE efficiency, however, is determined by the fixed operating temperatures and $\Delta T$. The fixed-temperature result therefore needs to be distinguished from the convective case discussed below.

Under convective boundary conditions, the situation is different. The Peltier heat generated at the metal–TE material interfaces contributes to the heat that must be exchanged with the external environment. The temperature difference across the TE material is then determined by the combined action of internal heat conduction, external convection, and current-induced interfacial heat transfer. Consequently, the operating temperature difference of a MetaLeg can differ from that of the corresponding bare metamaterial.

This change is reflected in the current–voltage characteristics in Figures 3a and 3b. Although $V_{OC}$ remains unchanged, the short-circuit current, $I_{SC}$, of the MetaLeg is lower than that of the corresponding bare metamaterial. The resulting current–voltage curve therefore exhibits a larger apparent electrical resistance, as illustrated in Figure 3c. The simulations further show that this resistance enhancement depends on both the convection coefficient $h$ and the CRF $g$: it becomes more pronounced as either $h$ or $g$ decreases (Figure 3d).

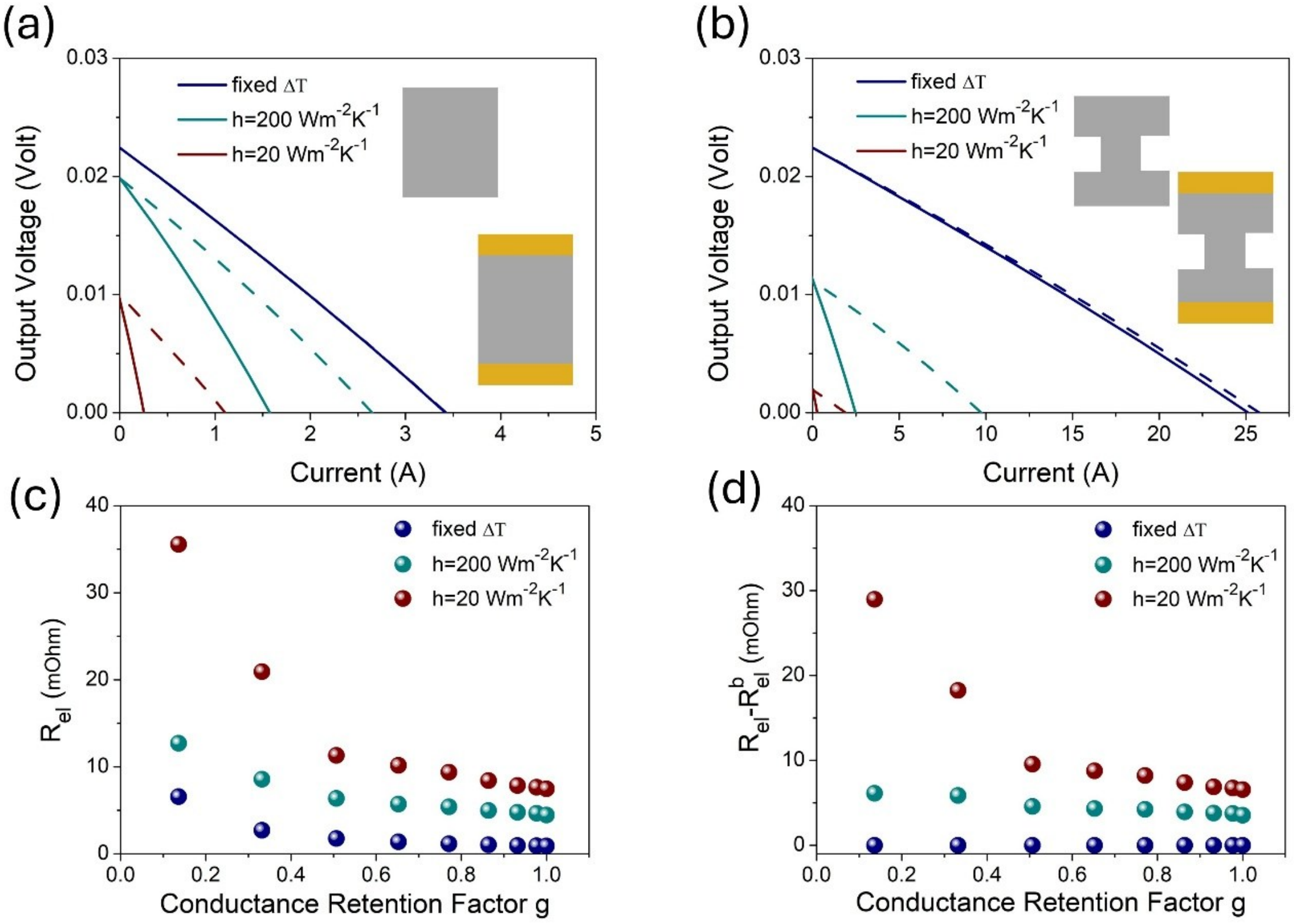

**Figure 3.** Current–Voltage characteristics and electrical-resistance response of bare metamaterials and complete MetaLegs under different thermal boundary conditions. (a,b) Output voltage as a function of electrical current for uniform geometry (a) and geometry-modulated structures (b). Solid lines represent bare metamaterials, whereas broken lines represent MetaLegs. (c) Electrical resistance of the MetaLeg and (d) its enhancement relative to the corresponding bare metamaterial, plotted as functions of the conductance-retention factor $g$. Results are shown for fixed-temperature boundary conditions and for convective boundary conditions with heat-transfer coefficients $h$ =200 and 20 $Wm^{-2}K^{-1}$.

To describe this behaviour analytically, the temperature-difference relation derived in Section 3.1 is extended to account for a nonzero electrical current and the associated Peltier heat at the contacts. The resulting expression is:

$$\Delta T = \frac{Bi\Delta T_{max} - SJL\tilde{T}/k}{g + Bi - SJL/k} \tag{21}$$

where $J$ denotes the electrical current density. For the fixed-temperature and convective-cooling cases considered in the manuscript, Equation (21) reduces to:

$$\Delta T = \frac{Bi\ \Delta T_{max} - SJLT_h/k}{g + Bi - SJL/k} \tag{22}$$

These expressions describe how the temperature difference across the MetaLeg responds to geometry modulation and current-induced interfacial heat transfer. In the convective regime treated by the model, the temperature difference increases monotonically as $g$ decreases. Thus, the TE efficiency of the MetaLeg, that mirrors $\Delta T$, also increases monotonically with decreasing $g$.

The electrical response can be analysed in terms of the differential resistance. Differentiating the voltage–current relation, with the temperature difference determined self-consistently by the thermal model, gives:

$$R_{el} = R_{el}^{b} + \frac{S^2 L}{A} \, \frac{gT_h + Bi \, T_a}{(g + Bi - SLJ/k)^2} \tag{23}$$

This differential resistance contains the ordinary electrical resistance of the thermoelectric leg together with an additional contribution arising from the current dependence of the temperature difference. Relative to the resistance of the bare thermoelectric material, the enhancement is:

$$\Delta R_{el} = R_{el} - R_{el}^{b} = \frac{S^2 L}{A} \, \frac{gT_h + Bi \, T_a}{(g + Bi - SLJ/k)^2} \tag{24}$$

Equation (24) makes explicit that the additional resistance is not a fixed parasitic contribution. It depends on the operating conditions and on the geometry through $g$. In particular, the enhancement vanishes under fixed-temperature boundary conditions, whereas under convective conditions it increases as $h$ decreases and as $g$ decreases. This behaviour distinguishes the Peltier-related resistance contribution from a conventional series contact resistance, which, to first approximation, adds a fixed electrical resistance independent of the external thermal boundary condition [33]. The two effects should therefore not be conflated.

For comparison with the numerical current–voltage curves, the differential resistance can be expressed in alternative forms. Rewriting Equation (23) gives:

$$R_{el} = R_{el}^{b} \left[ 1 + ZT_h \, \frac{g(g + Bi \; T_a/T_h)}{(g + Bi - SLJ/k)^2} \right] \tag{25}$$

and, using the electrical resistance of the corresponding cuboid thermoelectric material:

$$R_{el} = \frac{R_{el,o}^{b}}{g} \left[ 1 + ZT_h \, \frac{g(g + Bi \; T_a/T_h)}{(g + Bi - SLJ/k)^2} \right] \tag{25a}$$

The resulting resistance depends on the electrical current density $J$, because the current modifies the temperature difference through the Peltier contribution. Over the operating range from open circuit ($I=0$, $V=V_{OC}$) to short circuit ($I=I_{SC}$, $V=0$), the differential resistance varies relatively weakly in the cases examined. The value evaluated at $I=I_{SC}/2$ provides a useful estimate of the apparent resistance extracted from the simulated current–voltage characteristics.

Figure 4 compares the apparent resistance obtained from the finite-element simulations with the analytical estimates. The comparison considers the two thermoelectric materials investigated in this work, $Bi_2Te_{2.7}Se_{0.3}$ and $Cu_2Se$, and includes the simplified analytical expressions:

$$R_{el}^{I} \equiv R_{el}(I = 0) = \frac{R_{el,o}^{b}}{g} \left[ 1 + ZT_h \, \frac{g(g + Bi \; T_a/T_h)}{(g + Bi)^2} \right] \tag{26}$$

and

$$R_{el}^{II} = \frac{R_{el,o}^{b}}{g} \left[ 1 + ZT_h \, \frac{g}{g + Bi} \right] \tag{27}$$

The latter expression is obtained from the approximate Peltier-resistance relation [36] extended here to geometry-modulated metamaterials by applying the conductance-retention relation introduced in Equation (7):

$$R_{el}^{Peltier} = \frac{S^2 T_h}{G_{th} + hA} = \frac{S^2 T_h}{g \, G_{th}^{o} + hA} \tag{28}$$

The numerical results show that the analytical estimate of Equation (25) provides good quantitative agreement with the simulated apparent resistance, whereas the other expressions, Equations (26) and (27), respectively underestimate and overestimate it. The differences between the estimates are relatively small at small temperature differences and become more pronounced as the temperature difference increases. This comparison indicates that the analytical treatment captures the principal operating-condition and geometry dependences of the resistance enhancement, while the accuracy of simplified estimates is more sensitive to the magnitude of the temperature difference.

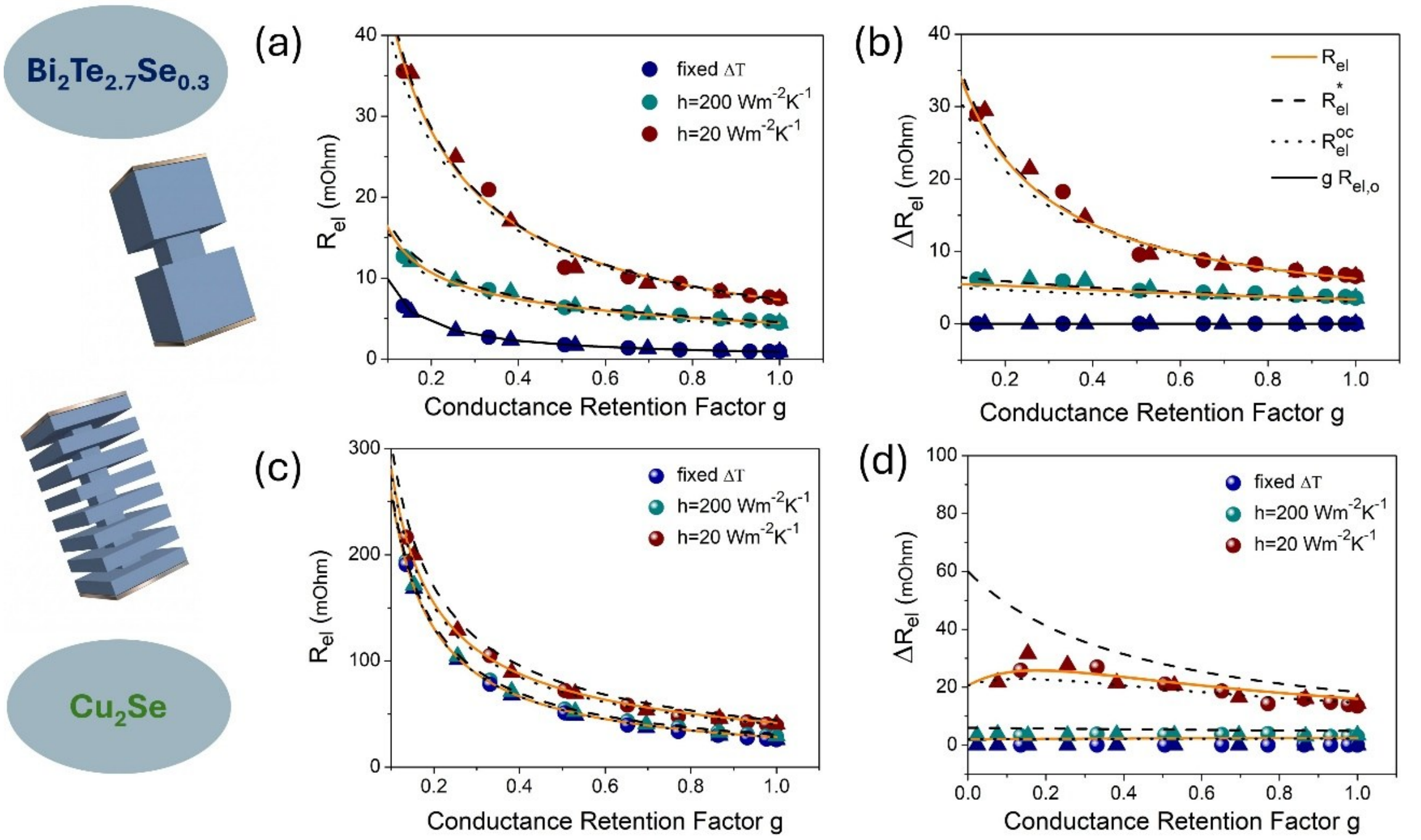

**Figure 4.** Electrical resistance and resistance enhancement of TE MetaLegs based on $Bi_2Te_{2.7}Se_{0.3}$ (a,b) and $Cu_2Se$ (c,d). Panels (a,c) show the electrical resistance, while panels (b,d) show its enhancement relative to the corresponding bare metamaterial, as functions of the conductance-retention factor (g). Symbols represent finite-element simulations: circles correspond to single-constriction geometries and triangles to multiple-constriction geometries. Lines represent analytical estimates: black, Eq. (7); orange, Eq. (25); dotted, Eq. (26); and dashed, Eq. (27). Results are shown for fixed-temperature and convective boundary conditions.

The maximum output power of the MetaLeg is obtained by combining the voltage–current relation with the current-dependent resistance. The resulting expression is:

$$P^{ML} = P_o \frac{g\ Bi^2}{(g + Bi)^2} \left[ 1 + ZT_h\ \frac{g(g + Bi\ T_a/T_h)}{\left(g + Bi - SLJ_{SC}/2k\right)^2} \right]^{-1} \tag{29}$$

or, using Equation (16),

$$P^{ML} = P^b \left[ 1 + ZT_h \frac{g(g + Bi\ T_a/T_h)}{\left(g + Bi - SLJ_{SC}/2k\right)^2} \right]^{-1} \tag{30}$$

Within the analytical model, Equation (30) expresses the maximum output power in terms of the conductance-retention factor and the additional resistance associated with the Peltier effect. It therefore extends the power-scaling relation for the bare metamaterial to the complete MetaLeg. In contrast to the bare metamaterial, the power response now also incorporates the influence of the metallic contacts through the current-dependent thermal balance.

Simplified estimates can be obtained by substituting the approximate resistance expressions from Equations (26) and (27) into the maximum-power relation. This gives

$$P^{ML,I} = P_o \frac{g\, Bi^2}{(g + Bi)^2} \left[ 1 + ZT_h\, \frac{g(g + Bi\; T_a/T_h)}{(g + Bi)^2} \right]^{-1} \tag{31}$$

and

$$P^{ML,II} = P_o \frac{g\, Bi^2}{(g + Bi)^2} \left[ 1 + ZT_h\, \frac{g}{g + Bi} \right]^{-1} \tag{32}$$

Figures 5 and 6 compare the output power calculated from the finite-element simulations with the analytical predictions for MetaLegs based on $Bi_2Te_{2.7}Se_{0.3}$ and $Cu_2Se$, respectively. The full analytical expression in Equation (30) reproduces the simulated power dependences on $g$ and the operating conditions. The simplified estimates obtained from Equations (31) and (32) also capture the main trends and provide useful approximations, although their accuracy depends on the operating regime and on the magnitude of the temperature difference.

The results establish that the metallic contacts do not simply add a constant series resistance to the thermoelectric leg. Rather, through the Seebeck-coefficient mismatch at the interfaces, they introduce a current-dependent Peltier contribution that couples the electrical response to the thermal boundary conditions. Under fixed-temperature conditions, this additional contribution does not modify the current–voltage characteristics within the present model. Under convective conditions, it modifies the temperature distribution and produces an additional resistance enhancement that depends on both $h$ and $g$.

The results establish the global character of the geometry dependence of TE performance in MetaLegs. Specifically:

- **The effect of geometry modulation on the TE performance metrics—temperature difference $\Delta T$, $V_{OC}$, efficiency, electrical resistance, output power—is described through the CRF $g$, within the analytical framework and operating conditions considered here.**

- **The performance exhibits a global geometry dependence: MetaLegs with different geometry-modulation profiles but the same CRF $g$ are predicted to exhibit the same TE performance, provided that the material properties and operating conditions are identical and the assumptions of the model are satisfied.**

In summary:

- The open-circuit voltage is unchanged by the presence of the metallic contacts in the model considered.
- Under fixed-temperature boundary conditions, the current–voltage characteristics of the bare metamaterial and MetaLeg coincide. Consequently, the geometry dependence of the output power follows the formalism developed for the bare metamaterial.
- Under convective boundary conditions, interfacial Peltier heat modifies the thermal balance and increases the apparent electrical resistance of the MetaLeg relative to that of the bare metamaterial.
- The additional resistance is operating-condition dependent: it increases as the convection coefficient $h$ and the conductance-retention factor $g$ decrease.
- The analytical description, including the full current-dependent resistance, quantitatively captures the finite-element results for the output power of the MetaLegs studied here.

### 3.3. Global geometry-optimization condition and geometry engineering

The preceding sections show that geometry modulation affects the performance of thermoelectric MetaLegs through the conductance-retention factor $g$, but that the resulting performance depends on the thermal boundary conditions. In particular, the dependence of output power on $g$ differs between fixed-temperature and convective operation.

Under fixed-temperature boundary conditions, the output power decreases monotonically as $g$ decreases. This behaviour follows from the increase in the electrical resistance associated with geometry modulation, while the temperature difference across the thermoelectric material remains prescribed by the reservoirs. Consequently, within the model considered here, the maximum output power under fixed-temperature conditions is obtained for the unmodulated cuboid geometry, corresponding to $g=1$.

Under convective boundary conditions, geometry modulation also changes the temperature difference established across the thermoelectric material. For the operating conditions considered in the preceding sections, decreasing $g$ increases the temperature difference and enhances the TE efficiency. The output power, however, exhibits a non-monotonic dependence on $g$, as shown in Figures 5 and 6. Thus, unlike the fixed-temperature case, the maximum-power condition is attained at an intermediate value of the conductance retention factor, $g_{opt}$.

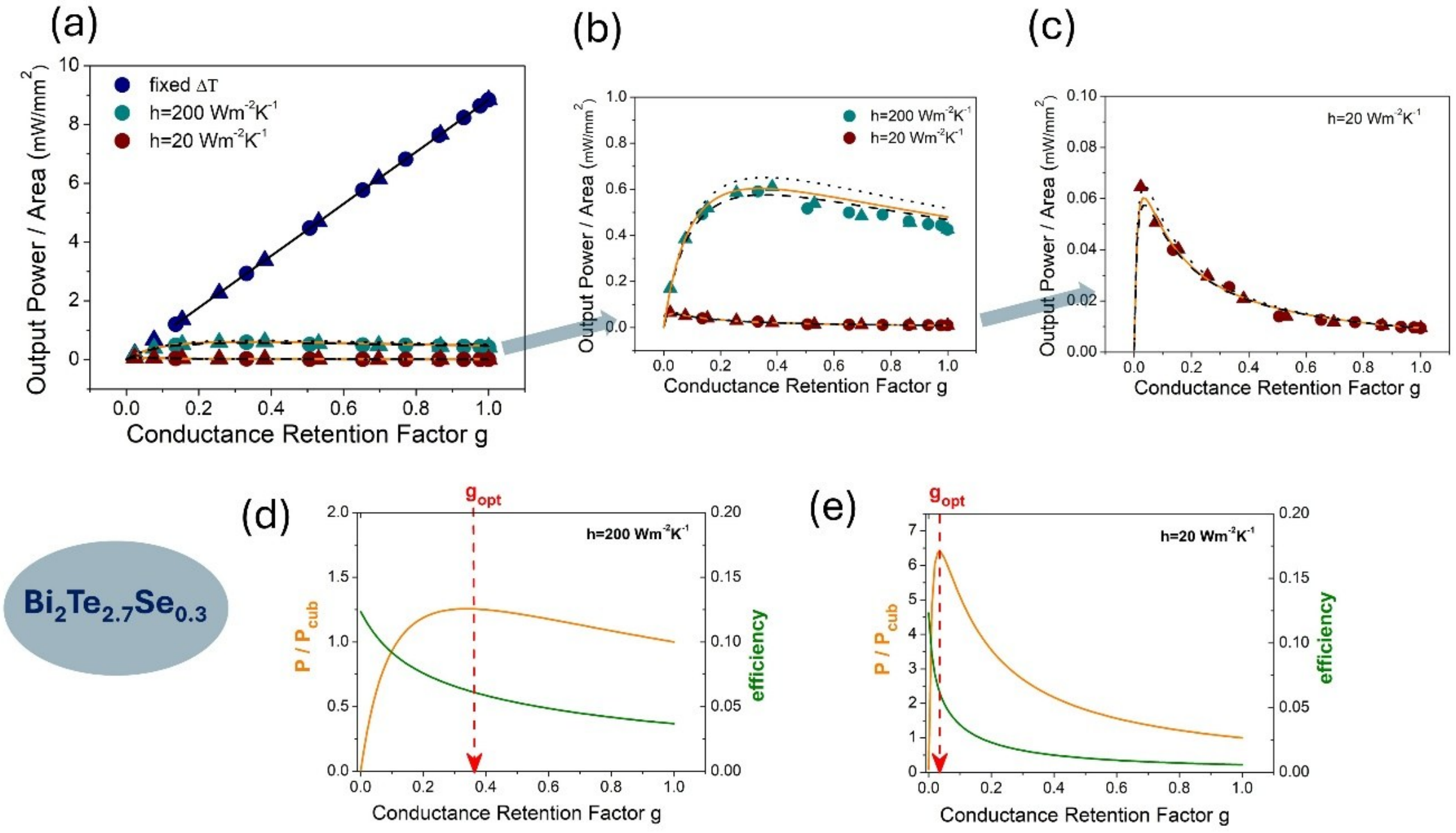

**Figure 5.** Output power and TE efficiency of MetaLegs based on $Bi_2Te_{2.7}Se_{0.3}$ as functions of the conductance retention factor g. (a) Output power per unit area for fixed-temperature and convective boundary conditions. (b,c) Enlarged views of selected regions of panel (a), highlighting the output-power dependence on $g$ under convective conditions. (d,e) Output power, normalized to that of the reference cuboid geometry, and TE efficiency as functions of $g$ for heat-transfer coefficients of (d) h=200 $Wm^{-2}K^{-1}$ and (e) h=20 $Wm^{-2}K^{-1}$. Symbols represent FEM simulations, while lines represent analytical calculations; the symbol, line-style, and colour conventions are the same as in Figure 4. The vertical dashed lines indicate the optimal conductance retention factor $g_{opt}$.

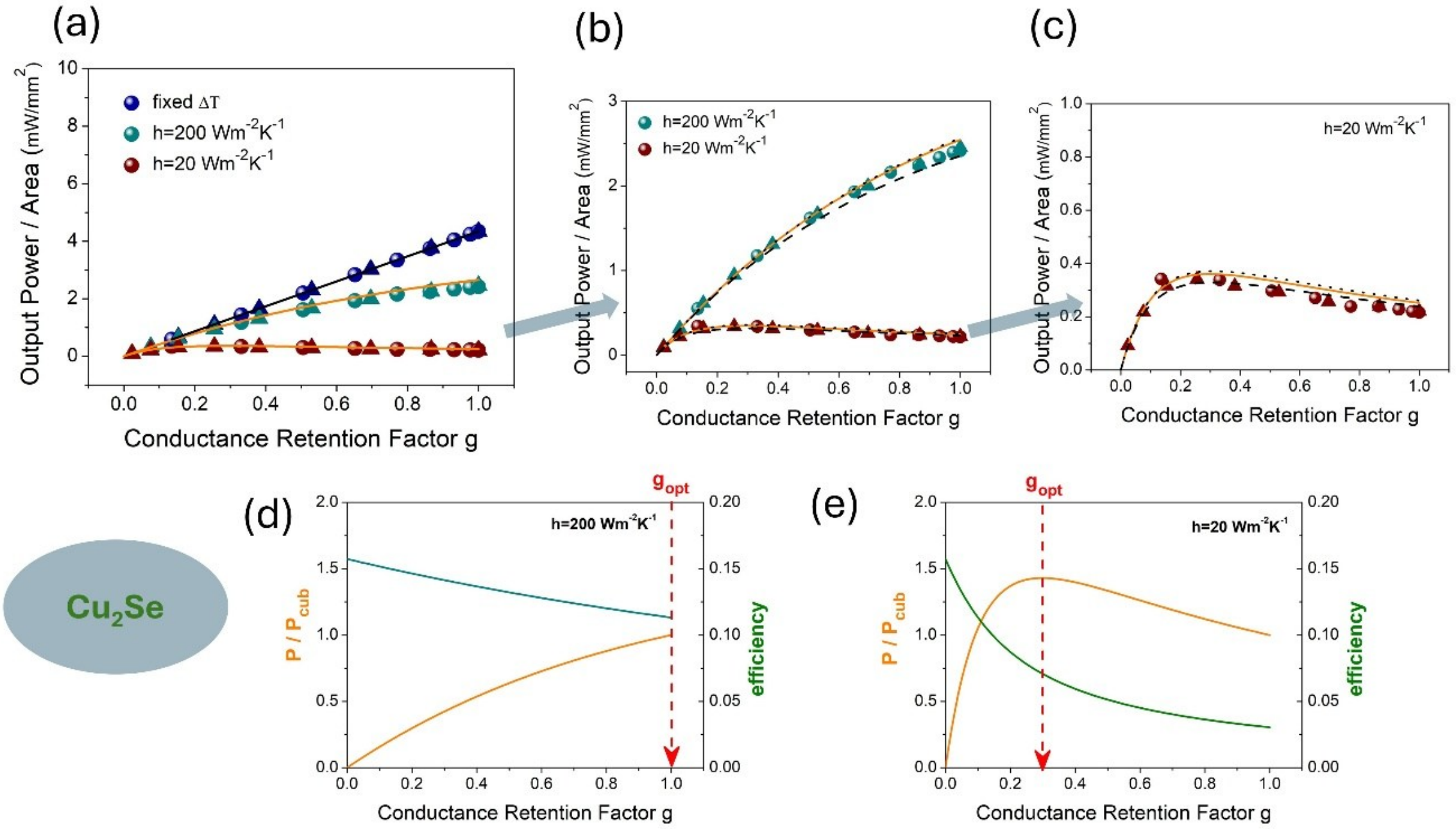

**Figure 6**. Output power and thermoelectric efficiency of MetaLegs based on $Cu_2Se$, presented in the same format as Figure 5. Panels (a–c) show the output power per unit area and enlarged views of selected regions, while panels (d,e) show the output power, normalized to that of the reference cuboid geometry, and TE efficiency as functions of the conductance-retention factor $g$, for heat-transfer coefficients of h=200 and 20 $Wm^{-2}K^{-1}$, respectively. Symbols represent FEM simulations, and lines represent analytical calculations. The vertical dashed lines indicate the optimal conductance retention factor $g_{opt}$.

The optimal value $g_{opt}$ can be identified graphically from the maximum of the output-power curves. More importantly, it can be obtained analytically by maximizing the expression for the MetaLeg output power with respect to $g$. The resulting optimization condition is:

$$g_{opt}^{ML} = \frac{Bi}{\sqrt{1 + Z\tilde{T}}} \tag{33}$$

For the fixed-temperature and convective-cooling configurations [$T_h$ ($h_1 = \infty$) and $h \equiv h_2$], the condition takes the form:

$$g_{opt}^{ML} = \frac{Bi}{\sqrt{1 + ZT_h}} \tag{34}$$

Equations (33) and (34) provide the maximum-power criterion in terms of the conductance-retention factor and the parameters governing the thermal and electrical response. In particular, they show that **the optimal geometry is determined by the Biot number, which characterizes the relative importance of external convection and internal heat** **conduction, together with the intrinsic TE properties of the material, represented by its figure of merit.**

**The physical interpretation of the optimization condition is a balance between heat conduction within the TE MetaLeg and heat exchange with the external environment.** Geometry modulation changes the internal conductance and thereby modifies this balance. In a MetaLeg, the interfacial Peltier heat provides an additional contribution to the thermal balance under operating current. Consequently, the optimal value of $g$ differs from that obtained for the bare metamaterial in Section 3.1. In the parameter range considered here, the Peltier contribution shifts the maximum-power condition toward stronger geometry modulation, so that a lower CRF is required to establish the optimum.

**The analytical optimization condition has a global character in the following sense: it is formulated in terms of $g$, rather than in terms of the particular geometrical dimensions used to realize the metamaterial.** Therefore, different geometry-modulation strategies can attain the same predicted maximum-power performance if they produce the same $g_{opt}$, provided that the assumptions underlying the conductance-retention description remain valid. The condition can thus be applied to different geometry families without deriving a separate maximum-power criterion for each shape.

Once $g_{opt}$ has been determined, the maximum output power can be evaluated using the formalism developed in Section 3.2. A simplified estimate follows from the approximate resistance expression $P^{ML,I}$ and is given by:

$$P_{opt}^{ML} \approx P^{ML,I}(g = g_{opt}^{ML}) = P_o \frac{Bi}{2\left(1 + \sqrt{1 + Z\tilde{T}}\right) + ZT^*} \tag{35}$$

where $P^{ML,I} = P^{ML}(I = 0)$, $T^* = (h_2 T_h + h_1 T_a)/(h_1 + h_2)$. For fixed $T_h$ $(h_1 = \infty)$ and convective cooling $h \equiv h_2$, $\tilde{T} = T_h$ and $T^* = T_a$. This approximation provides a convenient estimate of the maximum output power and makes explicit its dependence on the relevant operating and material parameters.

The analytical formalism therefore provides a practical route for engineering MetaLegs with a prescribed maximum-power condition. The design procedure consists of three steps:

1. **Geometry selection.** Select a geometry family capable of producing conductance retention below unity, $g<1$. There is no unique optimal shape: different geometries can, in principle, realize the same optimal CRF.
2. **Geometry description.** Determine the functional dependence of the conductance-retention factor on the characteristic geometrical parameters, $g=g(\{\chi\})$, where $\{\chi\}$ denotes the set of dimensions or geometric parameters describing the selected structure.
3. **Optimal geometry design**. Apply the analytical maximum-power condition to obtain $g_{opt}$,and then determine the corresponding geometrical parameters $\{\chi\}_{opt}$ from the relation $g(\{\chi\})= g_{opt}$.

As an example, for the *constricted* geometries considered in this work, the conductance-retention factor is related to the *constricted* geometry parameter $Tr$ through Equation (8).

Combining that geometrical relation with the maximum-power condition in Equation (33) gives the optimal constriction cross-sectional area:

$$A_c^{opt} = A \left[ \frac{Bi}{\sqrt{1 + Z\check{T}}} \right]^{1/n} \tag{36}$$

This relation provides a direct design rule for determining the constriction cross-sectional area of a MetaLeg operating at maximum output power under the specified convective conditions.

**Overall, the optimization framework separates the problem into two parts: the thermoelectric operating condition determines the required optimal conductance-retention factor, while the selected geometry determines how that factor is realized through its characteristic dimensions. This separation is the basis of the global geometry optimization approach developed here.**

## 4. Conclusions

The geometry dependence of the TE performance of MetaLegs has been investigated using analytical formalism and finite-element simulations. The results establish a scaling dependence of the TE performance metrics on the CRF g, defined as the ratio of the conductance of the geometry-modulated metamaterial to that of the corresponding uniform-geometry material. Within the model considered, geometry modulation affects the electrical and thermal conductances by the same factor. The CRF depends on the characteristic geometrical parameters $\{\chi\}$ and provides a common descriptor of the effect of geometry modulation on electrical and thermal transport, connecting the TE response to the characteristic geometrical parameters of the leg.

A central finding is that, within the analytical framework and operating conditions considered, the effect of geometry modulation on the TE performance metrics—including the temperature difference $\Delta T$, open-circuit voltage $V_{OC}$, efficiency, electrical resistance, and output power—is described through the CRF $g$. This establishes a global geometry dependence of MetaLeg performance: MetaLegs with different geometry-modulation profiles but the same CRF $g$ are predicted to exhibit the same TE performance, provided that their material properties and operating conditions are identical and the assumptions of the model are satisfied. Thus, the geometry dependence of performance can be described through a common scaling variable, independently of the specific geometry used to achieve a given value of $g$.

The effect of geometry modulation on the performance of MetaLegs depends strongly on the thermal boundary conditions. Under fixed-temperature boundary conditions, the output power decreases monotonically with decreasing $g$, owing to the increase in electrical resistance. Consequently, the uniform-geometry (cuboid) leg, corresponding to $g=1$, provides the maximum output power under these conditions.

Under convective boundary conditions, geometry modulation modifies the temperature difference established across the TE material by changing the balance between internal heat conduction and external convection. For the conditions investigated, a decrease in $g$ increases the temperature difference and enhances the TE efficiency. The output power, however, depends non-monotonically on $g$ and reaches a maximum at an optimal value $g_{opt}$.

The resulting global geometry optimization condition shows that the optimal CRF is determined by the Biot number and the intrinsic material figure of merit $ZT$. It expresses the balance between internal conduction and external convection, modified by the interfacial Peltier heat in the operating MetaLeg. Because the optimization condition is formulated in terms of $g$, rather than the specific geometrical dimensions used to realize the metamaterial, it provides a global criterion applicable to different geometry-modulation profiles.

The design procedure consequently separates the optimization of the thermoelectric response from the realization of a particular geometry. First, the analytical condition determines the optimal conductance-retention factor for the specified material and operating conditions. Then, the relation $g\{\chi\}$ between $g$ and the characteristic dimensions of a selected geometry is used to determine the corresponding optimal design. The optimal geometrical parameters $\{\chi\}$ can be determined by relating the geometry-specific function $g(\{\chi\})$ to the optimal value $g_{opt}$. This approach is illustrated for *constricted* geometries, for which the dependence of $g$ on the constriction dimensions provides a direct route to determining the optimal cross-sectional area.

The analysis of the complete MetaLeg also reveals the role of the metallic contacts and the Seebeck-coefficient mismatch at the material–metal interfaces. In the model considered, the open-circuit voltage remains unchanged by the presence of the contacts. Under fixed-temperature boundary conditions, the current–voltage characteristics of the bare metamaterial and the MetaLeg coincide. Under convective boundary conditions, however, interfacial Peltier heat modifies the thermal balance and increases the apparent electrical resistance relative to that of the bare metamaterial. This resistance enhancement depends on the operating conditions and increases as the convection coefficient $h$ and the CRF $g$ decrease. The analytical description, including the current dependence of the resistance, quantitatively reproduces the finite-element results for the MetaLegs investigated.

The present work establishes an analytical framework for understanding and optimizing the geometry-dependent performance of thermoelectric MetaLegs. By expressing the effect of geometry modulation through the CRF and deriving a global maximum-power optimization condition, it provides a systematic approach to selecting and designing geometries for improved TE performance under convective operating conditions.

**Author Contributions**

X.Z. Conceptualization; Methodology; Investigation; Formal analysis; Visualization; Writing.

**Conficts of interest**

There are no conflicts to declare.

**Data availability**

The data that support the findings of this study are included in the article.

**Funding**

This research received no external funding.